\documentclass[letter]{aa}  
\usepackage{orcidlink}
\usepackage{graphicx}
\usepackage{txfonts}

\hypersetup{colorlinks=true,linkcolor=black,citecolor=blue,filecolor=blue,urlcolor=blue}

\begin{document}

    \title{The Roasting Marshmallows Program with IGRINS on Gemini South VII: 
    A New Avenue for Probing Na in Ultra-hot Exoplanets
    }

    \author{
    Stefan~Pelletier\inst{1,2*}\orcidlink{0000-0002-8573-805X},
    David~Ehrenreich\inst{1,3}\orcidlink{0000-0001-9704-5405},
    Michael~R.~Line\inst{4}\orcidlink{0000-0002-2338-476X},   
    Valentina~Vaulato\inst{1,5}\orcidlink{0000-0001-7329-3471},
    Matteo~Brogi\inst{6,7}\orcidlink{0000-0002-7704-0153},
    Krishna~Kanumalla\inst{4}\orcidlink{0009-0005-4890-3326},    
    Jorge~A.~S\'anchez\inst{4}\orcidlink{0000-0002-9142-6378},
    and
    Peter~C.~B.~Smith\inst{8,4}\orcidlink{0000-0002-9946-5259}
    }

    \institute{
    \inst{1}Observatoire de Gen\`eve, D\'epartement d’Astronomie, Universit\'e de Gen\`eve, Chemin Pegasi 51, 1290 Versoix, Switzerland\\
    \inst{2}Department of Physics and Trottier Institute for Research on Exoplanets, Universit\'e de Montr\'eal, Montreal, QC, Canada\\
    \inst{3}Centre Vie dans l’Univers, Facult\'e des sciences de l’Universit\'e de Gen\`eve, Quai Ernest-Ansermet 30, 1205 Geneva, Switzerland\\
    \inst{4}School of Earth and Space Exploration, Arizona State University, 781 Terrace Mall, Tempe, AZ, 85287, USA\\
    \inst{5}Univ.\ de Toulouse, CNRS, IRAP, 14 Avenue Belin, 31400 Toulouse, France\\
    \inst{6}Dipartimento di Fisica, Università degli Studi di Torino,via Pietro Giuria 1, I-10125, Torino, Italy\\
    \inst{7}INAF -- Osservatorio Astrofisico di Torino, Via Osservatorio 20, I-10025, Pino Torinese, Italy\\
    \inst{8}Max-Planck-Institut für Astronomie, Heidelberg 69117, Germany\\
    \inst{*}\email{stefan.pelletier@umontreal.ca}
    }
   \date{Received XXX; accepted XXX}

  \abstract
   {
   Characterisations of sodium (Na) in exoplanets are nearly synonymous with transit spectroscopy of the 589\,nm doublet. 
   Meanwhile in thermal emission, the lower planet-to-star flux contrast in the optical makes the doublet challenging to probe.  
   At higher temperatures, however, additional atomic transitions become accessible in the near-infrared where the flux contrast is more favourable. 
   }
   {
   To investigate the feasibility of detecting Na in exoplanetary atmospheres via emission spectroscopy in the near-infrared. 
   }
   {
   We analyse previously published IGRINS dayside observations of the hot giant exoplanets WASP-77\,A\,b, WASP-121\,b and WASP-189\,b, and apply the cross-correlation method to search for Na signals in the $H$ and $K$-bands. 
   }
   {
   In addition to H$_2$O and CO detected on all three planets, we find Na emission signals in the atmospheres of the ultra-hot Jupiters WASP-121\,b and WASP-189\,b, but not in the hot Jupiter WASP-77\,A\,b. While H$_2$O and CO are well-matched by forward models, the observed Na signals are both stronger than expected and redshifted. While the continuous wavelength coverage of IGRINS enables two prominent Na near-infrared doublets at 2.207 and 2.337\,$\mu$m to be detected, similar observations with CRIRES+ in K2166 mode notably cannot reproduce the Na detection on WASP-121b due to key spectral features falling in wavelength gaps.  
   }
   {
   Dayside observations of Na spectral features in the near-infrared provide an alternative avenue for probing Na in exoplanets beyond the 589\,nm doublet. 
   This novel characterisation of Na lines forming deeper in the atmosphere where ionisation and NLTE effects are less significant opens new possibilities for learning about planetary climate, composition, and chemistry.
   }


    \authorrunning{Pelletier et al.}
    \titlerunning{Probing Na in the near-infrared}

   \maketitle
   \nolinenumbers

\section{Introduction}

The first detection of an exoplanet atmosphere was made via atomic Na~\citep{charbonneau_detection_2002}. This was done by measuring excess absorption during a planetary transit at the specific wavelengths corresponding to where Na has its strongest opacity, namely the 589\,nm doublet. Since then, Na has routinely been detected in numerous exoplanets, from both space-based lower resolution data, and ground based high resolution data, always via transmission spectroscopy of the same doublet~\citep[e.g.,][]{sing_continuum_2016, langeveld_survey_2022, sicilia_gaps_2025}.

\begin{figure*}[ht!]
\includegraphics[width=\linewidth]{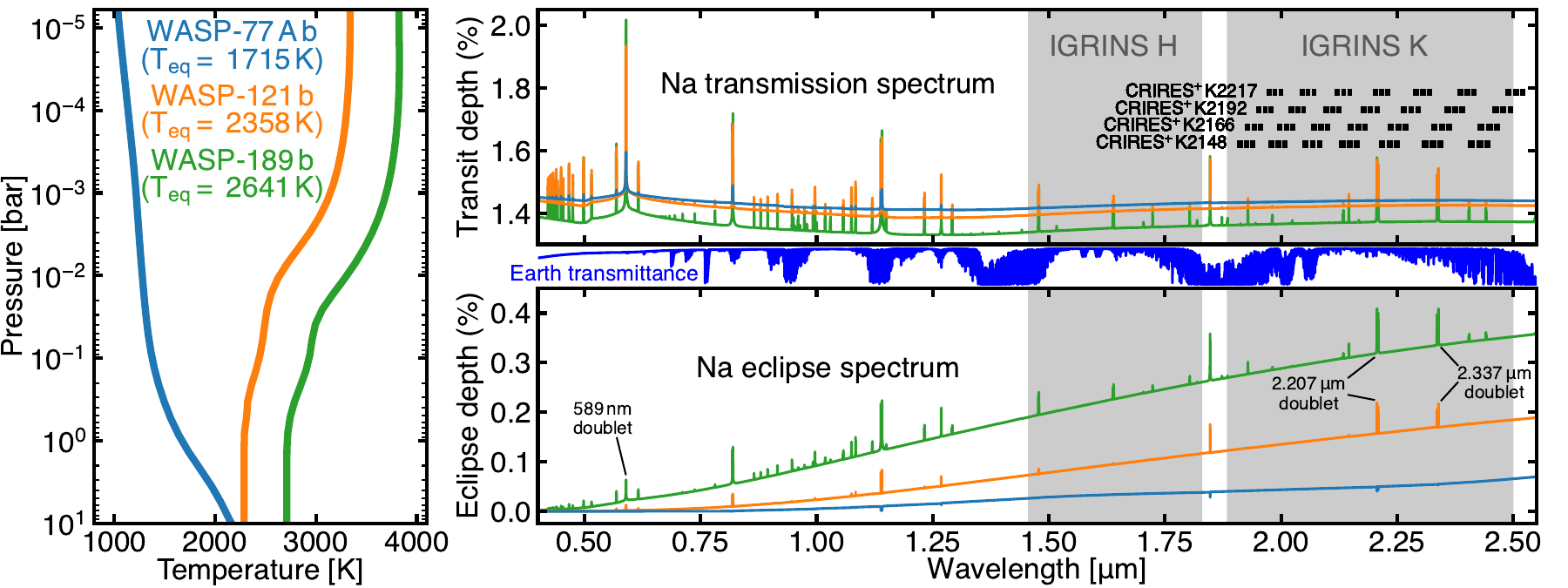}
\centering
\caption[]{Feasibility of detecting Na in hot giant exoplanets in the near-infrared.  
Left panel: Self-consistent temperature-pressure profiles for 
WASP-77\,A\,b, WASP-121\,b, and WASP-189\,b.  
Right panels: Associated Na transmission (top) and eclipse (bottom) spectra. 
Here each model is scaled to a common $R_p/R_s$ and host star spectrum (blackbody at 6500\,K) to allow for a better visual comparison. 
The gray shaded areas mark the IGRINS wavelength range while the black segments depict the coverage of different CRIRES$^+$ wavelength settings. 
In all cases, the 589\,nm doublet remains by far the best probe for Na in transmission. Meanwhile, the near-IR doublets at 2.207 and 2.337\,$\mu$m provide comparatively much more favourable flux contrasts in thermal emission.  Other notable Na features near 1.140 and 1.847\,$\mu$m fall at wavelengths where the transmittance of Earth's atmosphere (blue) is low. The $K$-band should therefore provide a promising avenue for probing Na in thermal emission of ultra-hot atmospheres.
}
\label{fig:Na_TP+specs}
\end{figure*}

A systematic study of 19 exoplanets observed with HST found that while H$_2$O abundances tend to be sub-solar to solar, Na (and K) are more consistent with solar to super-solar degrees of enrichment~\citep{welbanks_massmetallicity_2019}. 
However, it remains unclear whether alkali metals are, for some reason, intrinsically more abundant relative to a solar-like composition (compared to oxygen), or if measurements made from deep and broad lines may potentially be biased. 
In particular, model-based abundance inferences can be complicated considering that the shallower wings of the 589\,nm Na doublet remain an important pseudo-continuum opacity extending to the near-infrared~\citep{allard_new_2019}, while opaque Na spectral line cores can form at extremely low pressures where ionization and non-local thermodynamic equilibrium (NLTE) effects are important~\citep{barman_non-lte_2002}.
Uncertainties in modelling centre-to-limb variations and the Rossiter-McLaughlin effect can also significantly bias Na inferences from transit observations, especially for aligned systems~\citep[e.g.][]{carteret_rossiter-mclaughlin_2024, canocchi_probing_2024}. 

Despite strong signals being routinely detected in transmission, only a few tentative Na signals have been reported in thermal emission~\citep{hoeijmakers_mantis_2024, guo_elemental_2026}. As an example of the comparative difficulty of dayside spectroscopy of the 589\,nm Na doublet; even eight ESPRESSO 
dayside visits (28\,h in total) 
of the ultra-hot Jupiter WASP-121b do not show a clear signal at the expected position~\citep{hoeijmakers_mantis_2024}, while even a single transit visit (6\,h total) 
of the same target easily detects Na at high S/N~\citep{borsa_atmospheric_2021}. By comparison, Fe is strongly detected in both these data sets. 
Part of the difficulty in observing Na in emission is the generally very low planet-to-star flux contrast at optical wavelengths,
whereas Fe has many more spectral lines extending to redder wavelengths.

While Na is best known for its 589\,nm doublet, it also has other features, albeit with significantly lower opacity.
Interestingly, many of these have a strong temperature dependence, becoming more pronounced in the ultra-hot ($\gtrsim$ 2000\,K) regime. 
In combination with the better planet-to-star flux contrast at longer wavelengths, this makes some of these near-IR spectral features an opportune avenue for probing Na in emission spectra of hot planetary atmospheres.   
In this work, rather than via transit spectroscopy of the 589\,nm doublet, we investigate the feasibility of detecting Na in near-IR dayside observations of hot exoplanets.

\section{Observations and methods} \label{sec:methods}

We used archival IGRINS 
dayside observations of WASP-77\,A\,b~\citep[3 visits,][]{smith_combined_2024}, WASP-121\,b~\citep[2 visits,][]{smith_roasting_2024} and WASP-189\,b~\citep[2 visits,][]{sanchez_stellar_2026} taken as part of the Roasting Marshmallows program~\citep{brogi_roasting_2023, panwar_roasting_2025, kanumalla_roasting_2026}. We refer the reader to the original papers analysing these data for more information regarding the observations. Data sets were chosen based on the criteria of having already published high-quality pre- plus post-eclipse IGRINS visits of well-characterised transiting hot or ultra-hot Jupiter systems. 

We re-analysed all 
observations as described in \cite{bazinet_subsolar_2024}, to which we refer the reader for more details. 
In short, the data were cleaned of telluric and stellar contamination using a standard Principal Component Analysis-based detrending framework. 
All seven time series were treated uniformly, with 4 principal components removed in each case,
although we obtain similar results with anywhere between 2 and 10 components. 

Atmospheric models of 
WASP-77\,A\,b \citep[1.230\,R$_{\mathrm{Jup}}$, 1.667\,M$_{\mathrm{Jup}}$, T$_{\mathrm{eq}}$ = 1715\,K,][]{cortes-zuleta_tramos_2020}, 
WASP-121\,b \citep[1.852\,R$_{\mathrm{Jup}}$, 1.183\,M$_{\mathrm{Jup}}$, T$_{\mathrm{eq}}$ = 2358\,K,][]{delrez_wasp-121_2016}, and 
WASP-189\,b \citep[1.619\,R$_{\mathrm{Jup}}$, 1.99\,M$_{\mathrm{Jup}}$, T$_{\mathrm{eq}}$ = 2641\,K,][]{lendl_hot_2020} were generated using SCARLET~\citep{benneke_strict_2015} 
from self-consistent vertical temperature profiles (Figure~\ref{fig:Na_TP+specs}, left panel) assuming a solar-like composition 
in chemical equilibrium as determined by \texttt{FastChemCond}~\citep{kitzmann_fastchem_2024}.  Considered line opacities computed using \texttt{pyROX}~\citep{regt_pyrox_2026} include H$_2$O~\citep{polyansky_exomol_2018}, CO~\citep{li_rovibrational_2015}, and Na~\citep{allard_new_2019}. 
Individual absorber templates were computed at a spectral resolution of $R =$ 250\,000 and then convolved with both a rotational (assumed synchronous) broadening kernel and an $R =$ 45\,000 instrumental (Gaussian) kernel. 
Of particular interest; while the 589\,nm doublet dominates the transmission spectrum, 
Na has spectral features near 0.819, 1.140, 1.847, 2.207 and 2.337\,$\mu$m that notably have expected larger amplitudes than the optical doublet in planet-to-star flux contrast (Figure~\ref{fig:Na_TP+specs}, right panels). While some of these fall in water bands of Earth's atmosphere~\citep[][]{noll_atmospheric_2012}, 
the 2.207 and 2.337\,$\mu$m doublets are well observable in the $K$-band.

We cross-correlated generated single-species templates of H$_2$O, CO, and Na with the detrended data. 
Although additional chemical species (e.g.\ OH, Fe, and Mg) have been previously detected on WASP-121b and WASP-189b from these data, we limit our inclusion of previously explored species to H$_2$O and CO as these are the only ones detected on all three planets of our sample and can thus serve as a benchmark. 
Calculated cross-correlation function (CCF) values were then phase-folded for different planet Keplerian ($K_p$) and systemic ($V_{\mathrm{sys}}$) velocities to produce standard $K_p$-$V_{\mathrm{sys}}$ S/N maps~\citep[e.g.][]{pelletier_where_2021}.

\begin{figure*}[ht!]
\includegraphics[width=\linewidth]{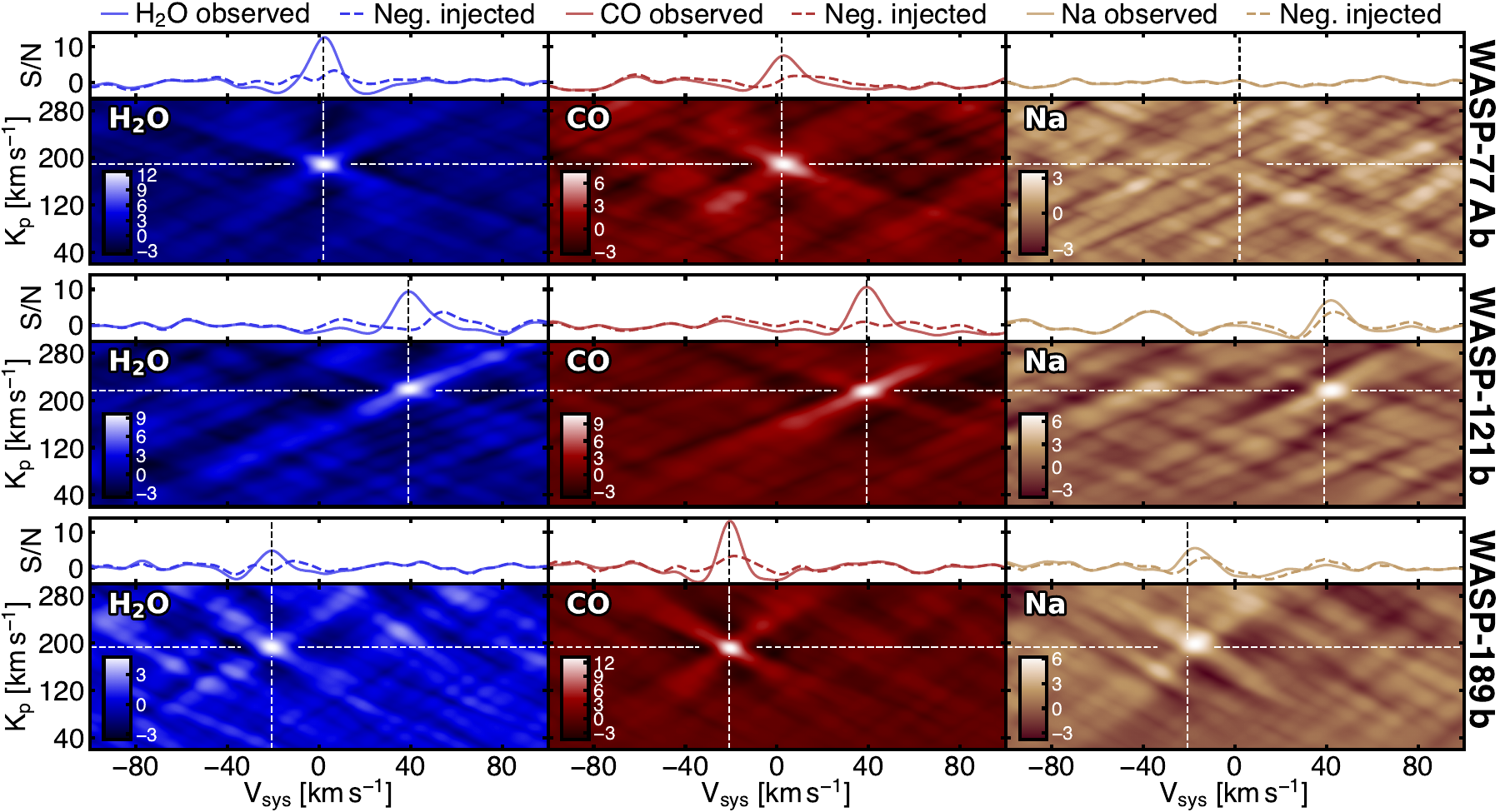}
\centering
\caption[]{Cross-correlation S/N maps of H$_2$O, CO, and Na from IGRINS dayside observations of WASP-77Ab (top), WASP-121b (middle), and WASP-189b (bottom). Each column corresponds to a chemical species (H$_2$O left, CO middle, Na right). For each map, the associated top panel shows a slice of the CCF map at the best $K_p$ before (solid) and after (dashed) negatively injecting a 
forward model. 
While H$_2$O and CO are ubiquitously detected, Na is observed 
on WASP-121b and WASP-189b but not on the colder WASP-77Ab, consistent with model predictions.
}
\label{fig:ccf}
\end{figure*}

\section{Results and discussion}\label{sec:results}

We reproduce the previously reported cross-correlation detections of H$_2$O and CO in all three planets, consistent with the original analyses of these data sets, and additionally report detections of Na emission on WASP-121b and WASP-189b (Figure~\ref{fig:ccf}).  
While we do not find any Na signal in WASP-77Ab, this is not surprising given the expected weakness of the IR spectral features at lower temperatures  (Figure~\ref{fig:Na_TP+specs}).

\subsection{Negative injection test}

To test the sensitivity of these data sets to probed chemical species, we negatively inject the generated eclipse depth models for each planet (correctly scaled to the known planetary and stellar parameters) at their respective $K_p$ and $V_{\mathrm{sys}}$.
We find that the strength of the observed H$_2$O and CO signals roughly match model expectations (Figure~\ref{fig:ccf}).  For Na, however, the negatively injected models only partially cancel-out the Na signals on WASP-121b and WASP-189b, indicating a mismatch between forward model and observations. Meanwhile for WASP-77Ab, 
negatively injecting its simulated dayside atmosphere has almost no effect on the CCF, 
consistent with the data effectively having no sensitivity to an Na signal. In effect, the non-detection of Na in the dayside atmosphere of WASP-77Ab should not be interpreted as evidence against Na being abundant in the gas phase, rather that these data cannot constrain its presence (or absence).

\subsection{Velocity offset and alias verification}

While for all three planets the H$_2$O and CO signals are well aligned with one-another in cross-correlation space, Na appears notably redshifted in comparison (Figure~\ref{fig:ccf}). 
We note that although measured absolute radial velocity offsets can be affected by various methodological aspects and assumptions~\citep[e.g.][]{smith_combined_2024, pelletier_breaking_2026}, 
here the Na shifts are measured relative to other detected species.

Measured offsets in $V_\mathrm{sys}$ between species in dayside observations can arise due to different atmospheric pressure levels with various wind fields being probed~\citep[e.g.][]{showman_atmospheric_2009}, and/or inhomogeneities in the planetary atmosphere~\citep[e.g.][]{brogi_roasting_2023}. Indeed, dynamically complex and chemically asymmetric atmospheres have previously been reported for both WASP-121b~\citep{seidel_vertical_2025} and WASP-189b~\citep{prinoth_titanium_2022}. One possible explanation for the observed redshited Na signals would then be if WASP-121b and WASP-189b have high-altitude day-to-night winds from which this Na signal originates. In such a scenario of observing the planets near opposition, the sub-to-anti-stellar high-altitude flow of gas would be overall redshifted relative to the observer. In contrast, compared to this stronger-than-expected Na emission, H$_2$O and CO would probe higher pressures on average, where Doppler effects from the planetary rotation and any equatorial jet present dominate.  As these can induce velocity components both towards and away from the observer, they would not necessarily produce a significant net velocity shift. Na lines would therefore trace this day-to-night redshifted wind component while other species would probe deeper atmospheric regions, unaffected by this higher altitude wind component. 
Investigations of other ultra-hot Jupiters will be needed to verify if redshifted Na emission is ubiquitous, or unique to just WASP-121b and WASP-189b.

We also explore the possibility for the Na velocity offsets being due to 
aliasing with spectral features from other chemical species that coincidently fall at similar wavelengths as the Na doublets, finding this to be unlikely (see Appendix~\ref{appendix:alias}). 
We further confirm that both the 2.207 and 2.337\,$\mu$m components are individually detected and similarly redshifted (see Appendix~\ref{appendix:double}).

\subsection{Na observability with CRIRES+}

Given the Na signal seen with IGRINS on WASP-121b, we aimed to verify these results in previously analysed CRIRES$^+$ $K$-band data of the same planet. 
Surprisingly, while the CRIRES$^+$ data showed similarly H$_2$O and CO detections, no observable Na signal was seen (Figure~\ref{fig:gaps}, left panel). Upon further investigation, we realised that the K2166 mode used for those CRIRES$^+$ observations has the Na infrared doublets largely falling in wavelength gaps of the detectors (Figure~\ref{fig:gaps}, right panels).  For future observations of ultra-hot Jupiters aiming to probe Na in addition to H$_2$O and CO using CRIRES$^+$, we recommend 
instead using the K2192 (or in some cases K2148) setting (see Appendix~\ref{appendix:gaps}).

\subsection{Implications of Na near-IR observability}

The ability to probe Na from near-IR dayside observations opens a new avenue for characterising the refractory composition of exoplanets, and linking this to both condensation processes and planet formation.
In particular, Na resides in a chemically interesting regime of still being refractory in nature, but having a condensation temperature $\sim$400\,K lower than typical rock-forming elements such as Fe, Mg, or Si~\citep{lodders_solar_2003}. Elemental abundance ratios such as Na/Fe or Na/Ti can therefore trace the formation of different nightside cloud species~\citep[e.g.][]{pelletier_vanadium_2023}, while volatile-to-refractory ratios (C/Na, O/Na) can probe the relative proportions of ices and rocks accreted during formation~\citep[e.g.][]{chachan_breaking_2023}.
This notably extends the range of species that can be probed in ultra-hot Jupiter atmospheres with IGRINS, enabling Na to be observed simultaneously with other key species such as H$_2$O, CO, OH, Fe, Mg, Si, and Ti~\citep{sanchez_stellar_2026}.

Measuring Na in emission via spectral features with weaker opacity but better flux contrasts also bypasses 
some of the challenges of measuring abundances from transit spectroscopy of the 589\,nm doublet probing very low atmospheric pressures susceptible to ionisation, NLTE, and potentially non-hydrostatic effects. 
Dayside observations of the 2.207 and 2.337\,$\mu$m doublets also entirely avoids the problems of contamination from difficult-to-model planet-occulted line-distortions, 
which can be severe for Na~\citep[e.g.][]{mounzer_espresso_2025}.
These 
near-IR lines being from transitions that do not involve the ground state (unlike the 589\,nm resonance doublet) can also act as a sensitive atmospheric temperature probe via their strong dependence on the electron population of different excited states~\citep{lind_non-lte_2022}, and have the added benefit of being negligibly affected by interstellar medium absorption~\citep{rock_puzzling_2017}.

\section{Conclusions}\label{sec:conclusion}

We explored the prospects for probing Na in the near-infrared, detecting it in IGRINS dayside observations of the ultra-hot Jupiters WASP-121b and WASP-189b via emission doublet features near 2.207 and 2.337\,$\mu$m.
This notably provides an alternative avenue for probing Na beyond transmission spectroscopy of the 589\,nm doublet, enabling constraints of its abundance simultaneously with other chemical species such as H$_2$O and CO at overlapping wavelengths with a single instrument. Measuring Na simultaneously to both more volatile species such as C and O (via H$_2$O, CO, and OH), and more refractory species such as Fe, Mg, and Ti allows for the determination of key elemental ratios that trace both cloud formation and a planet's accretion history.

\section*{Data availability}
All extracted IGRINS spectra used in this work are available at \url{https://archive.gemini.edu/searchform}.

\begin{acknowledgements}
Based on observations obtained at the international Gemini Observatory, a program of NSF NOIRLab, which is managed by the Association of Universities for Research in Astronomy (AURA) under a cooperative agreement with the U.S. National Science Foundation on behalf of the Gemini Observatory partnership: the U.S. National Science Foundation (United States), National Research Council (Canada), Agencia Nacional de Investigaci\'{o}n y Desarrollo (Chile), Ministerio de Ciencia, Tecnolog\'{i}a e Innovaci\'{o}n (Argentina), Minist\'{e}rio da Ci\^{e}ncia, Tecnologia, Inova\c{c}\~{o}es e Comunica\c{c}\~{o}es (Brazil), and Korea Astronomy and Space Science Institute (Republic of Korea). This work used the Immersion Grating Infrared Spectrometer (IGRINS) that was developed under a collaboration between the University of Texas at Austin and the Korea Astronomy and Space Science Institute (KASI) with the financial support of the US National Science Foundation 27 under grants AST-1229522 and AST-1702267, of the University of Texas at Austin, and of the Korean GMT Project of KASI.
Data used in this work are from Gemini/IGRINS programs GS-2020B-Q-249, GS-2021B-Q-113, GS-2022-LP-206, GS-2023A-Q-231, and GS-2023A-Q-222.
This project has been carried out within the framework of the 
NCCR 
PlanetS supported by the Swiss National Science Foundation (SNSF) under grant 51NF40\_205606. 
S.P.\ acknowledges funding from the Scientific Vanguard Fund of the Courtois Foundation and the Trottier Institute for Research on Exoplanets. This work was supported by grant https://doi.org/10.69777/377645 from the Fonds de recherche du Québec and by the Center for research in astrophysics of Québec (AstroQuébec). 
D.E.\  acknowledges funding from the SNSF for project 2000-1-243070 MIRAGE.
V.V.\ acknowledges funding from the French National Research Agency (ANR) project ExoATMO (ANR-25-CE49-6598).
This publication makes use of The Data \& Analysis Center for Exoplanets (DACE), which is a facility based at the University of Geneva (CH) dedicated to extrasolar planets data visualization, exchange and analysis. DACE is a platform of the Swiss NCCR PlanetS, federating the Swiss expertise in Exoplanet research. 
\end{acknowledgements}

\bibliographystyle{aa}
\bibliography{IGRINS_Na}

\clearpage

\begin{appendix}

\onecolumn
\nolinenumbers

\section{Alias verification}\label{appendix:alias}

\begin{figure*}[ht!]
\includegraphics[width=\linewidth]{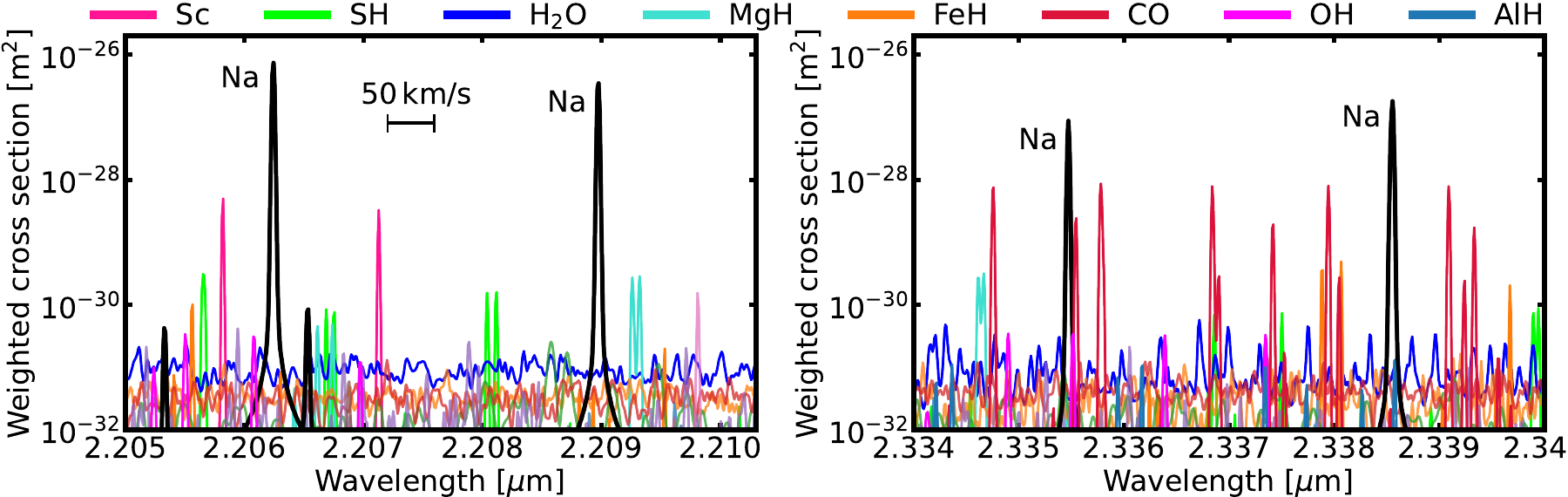}
\centering
\caption[]{Spectral alias verification for both the 2.207\,$\mu$m (left) and 2.337\,$\mu$m (right) Na doublets.  Shown are the weighted cross sections of Na (black) compared to other chemical species (coloured). No notable strong spectral features fall within $\sim \pm$50\,km\,s$^{-1}$ of any of the main Na lines, except in the case of the blue component of the 2.337\,$\mu$m doublet which closely overlaps with both a strong CO and a weaker OH line. 
}
\label{fig:alias}
\end{figure*}

As Na only has a few strong lines, it is susceptible to aliasing with spectral features of other chemical species. This can create false positives if these coincidently have transitions at similar wavelengths~\citep[e.g.][]{borsato_mantis_2023}. To investigate potential aliasing sources, we compiled all available molecular and atomic (neutral, single, and doubly ionised) cross sections on the DACE platform~\citep{grimm_helios-k_2021} 
and compared these to Na, weighted by their expected abundance assuming a solar-like composition in chemical equilibrium (Figure~\ref{fig:alias}). 
We find that of the four main Na features in the $K$-band, the shorter wavelength component of the 2.337\,$\mu$m doublet closely overlaps with both a strong CO line, and a weaker OH line. Meanwhile, the other three Na lines appear to be relatively isolated, with all other notable features (e.g.\ a Sc line at 2.2055\,$\mu$m) falling more than 50$\,$km$\,$s$^{-1}$ away. 
We further tested simulating high S/N observations where we injected a forward model considering all available opacity sources except Na, and cross-correlating these with a Na template, finding no significant positive aliasing signal.
We therefore consider it unlikely that the observed Na signals on WASP-121b and WASP-189b are due to aliasing with other chemical species.  However, we cannot rule out the possibility of unknown strong lines missing from the opacity database used.

\section{Individual doublet analysis}\label{appendix:double}

\begin{figure*}[ht!]
\includegraphics[width=\linewidth]{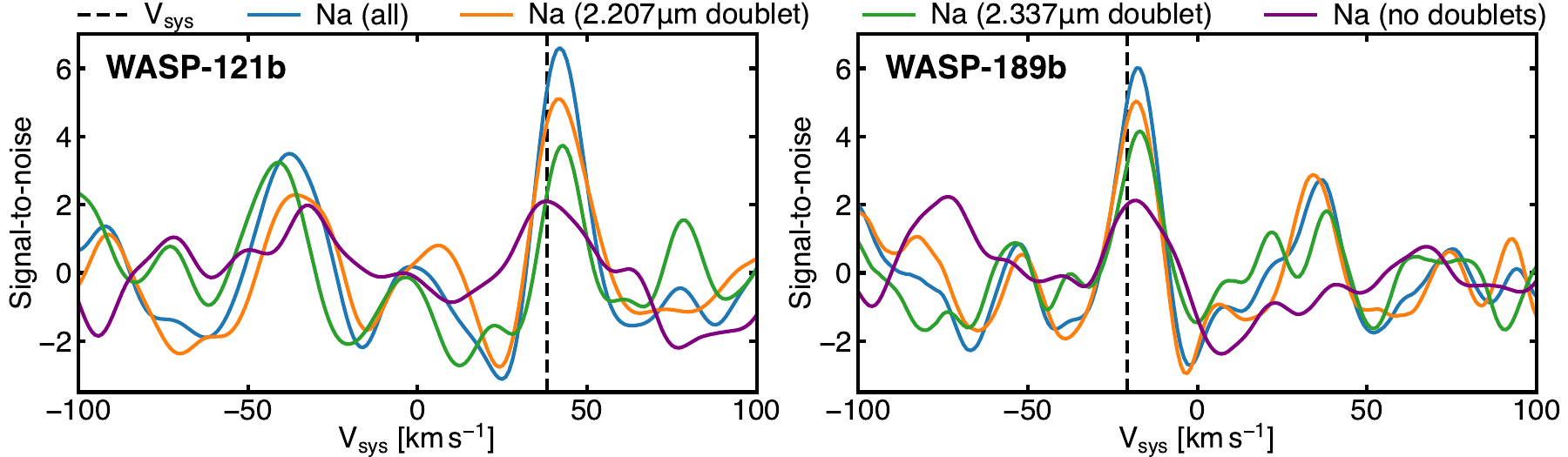}
\centering
\caption[]{Contribution of each near-IR Na doublets to the CCF signal for the WASP-121b (left) and WASP-189b (right) IGRINS data sets.  In each case, both the 2.207 and 2.337\,$\mu$m Na doublets contribute to the total signal, indicating that the detection is not driven by a single component.  
For both WASP-121b and WASP-189b, the 2.207\,$\mu$m produces a stronger signal, consistent with the fact that it is expected to have a slightly higher flux contrast than the 2.337\,$\mu$m doublet (Figure~\ref{fig:Na_TP+specs}, bottom right panel) owing to its higher opacity (Figure~\ref{fig:gaps}, right panels).
}
\label{fig:individual}
\end{figure*}

Chemical species with only a few spectral features can more easily pick up cross-correlation signals from aliases or remaining residuals in the data, potentially leading to a false positive detection. We therefore verify that the observed Na signals indeed come from both doublets, rather than being driven disproportionally by one. We find that for WASP-121b and WASP-189b, the 2.207 and 2.337\,$\mu$m Na doublets are individually detected, and have similar redshifts (Figure~\ref{fig:individual}). In both exoplanets, the 2.207\,$\mu$m doublet produces a stronger signal, consistent with the expected larger line contrast of those features (Figure~\ref{fig:Na_TP+specs}, bottom right panel). 
Interestingly, even removing both doublet still yields a slight (albeit marginal) positive correlation for both planets, potentially indicating contribution from other, weaker Na lines in the $H$ and $K$-bands.
The detection of both doublets individually increases the probability that these are due to real Na signals rather than false positives.

\section{CRIRES$^+$ K-band observing modes}\label{appendix:gaps}

\begin{figure*}[ht!]
\includegraphics[width=\linewidth]{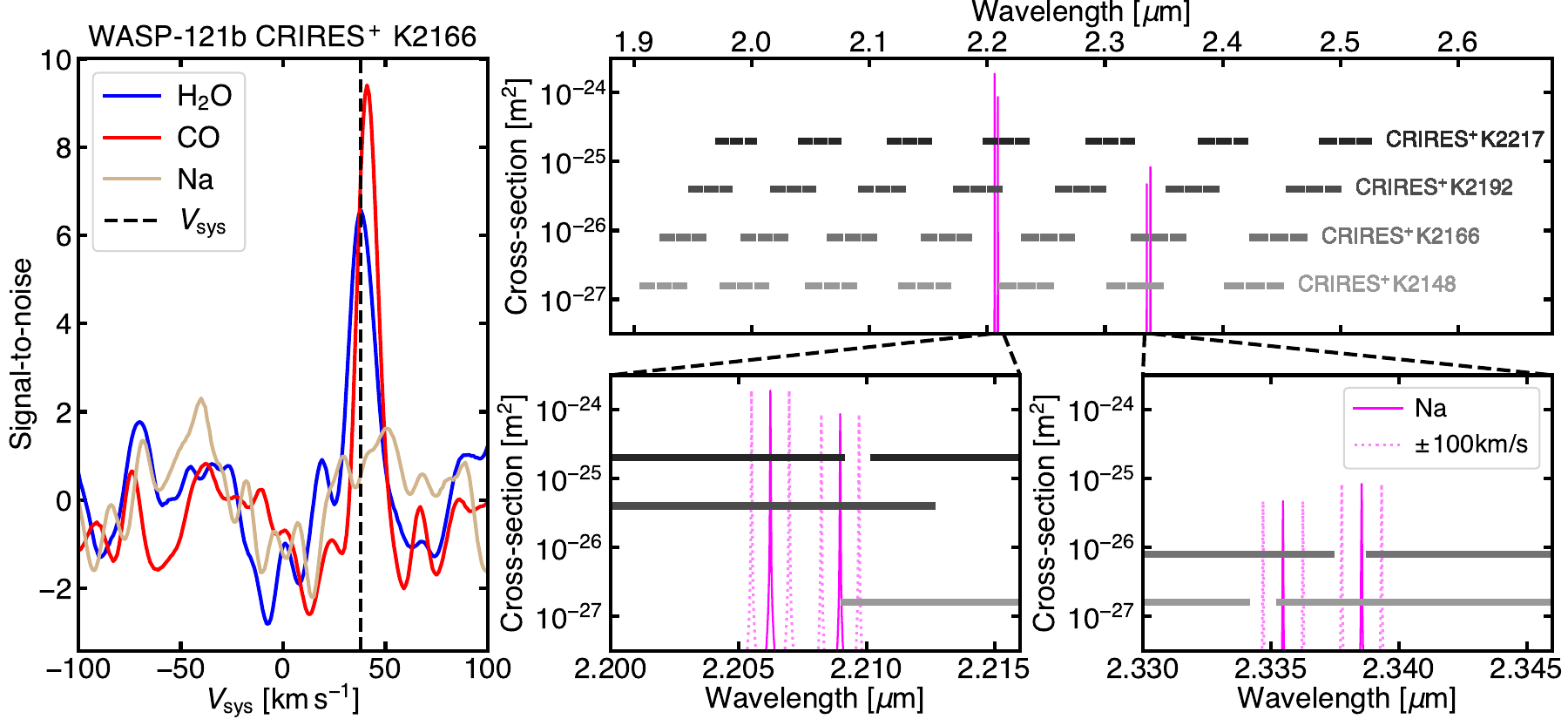}
\centering
\caption[]{Exploration of the ability to probe Na using CRIRES$^+$. 
Left: Cross-correlation results for H$_2$O, CO, and Na on the CRIRES$^+$ K2166 dayside observations of WASP-121b from \cite{pelletier_crires_2025}.  
Top right: Position of the 2.207 and 2.337\,$\mu$m doublets relative to the wavelength coverage of different CRIRES$^+$ settings. 
Bottom middle: Zoom in on the 2.207\,$\mu$m Na doublet showing how 
both components are only fully covered for a wide range of radial velocity shifts by the K2192 mode.
Bottom right: Zoom in on the 2.337\,$\mu$m Na doublet showing how only the K2166 and K2148 modes cover both features, although only partially as these fall near detector gaps. The non detection of Na on WASP-121b is likely due to the specific K2166 mode of CRIRES$^+$ used only fully covering one of the four main Na spectral features in the $K$-band.
}
\label{fig:gaps}
\end{figure*}

We analysed the readily available reduced CRIRES$^+$ dayside data from \cite{pelletier_crires_2025} to confirm the Na signal on WASP-121b observed here with IGRINS. While we were able to reproduce similar H$_2$O and CO detections, we notably found no evidence of any Na signal (Figure~\ref{fig:gaps}, left panel). Unlike the IGRINS data set, however, the CRIRES$^+$ observations showed almost no sensitivity to Na from injection recovery tests. Indeed, this is due to some of the key observable Na features in the near-IR falling in detector gaps of the used K2166 wavelength setting. We note that in addition to the larger gaps between spectral orders, each CRIRES$^+$ spectral order itself is covered by three separate detectors that each have small wavelength gaps between them.  Unfortunately, these small gaps often coincide with some of the 2.207 and 2.337\,$\mu$m doublet components (Figure~\ref{fig:gaps}, right panels).


For atmospheric studies seeking to probe Na in emission with CRIRES$^+$, we therefore recommend using the K2192 wavelength setting to at least fully catch the stronger of the two $K$-band doublets at 2.207\,$\mu$m.  Alternatively, the K2148 mode may be preferable in scenarios when a large redshift of the planetary signal is expected (e.g.\ when targetting pre-eclipse observations when the observed target is moving away from the observer). However, the K2148 mode should specifically be avoided if a significantly blueshifted planetary signal is expected, as this may result in 2 of the 3 otherwise observable spectral features near detector or order edges to fall outside the covered wavelength range (Figure~\ref{fig:gaps}, bottom panels). Meanwhile, this is not an issue for other instruments such as IGRINS, IGRINS-2, GIANO, or SPIRou that cover the $K$-band continuously.

\end{appendix}

\end{document}